\documentclass[manuscript]{aastex63}
\usepackage{graphicx}
\usepackage{supertabular}
\usepackage{longtable}
\usepackage{CJK}
\usepackage{tikz}
\usepackage{threeparttable}
\usepackage{amsmath}
\usepackage{xcolor}
\usetikzlibrary{shapes,arrows}
\received{----}
\revised{----}
\accepted{2026 December 17}
\submitjournal{ApJ}
\defcitealias{2024ApJ...966...25R}{Paper I}

\begin{document}
\begin{CJK*}{UTF8}{gbsn}
\title{The Star Formation History in Local Group Galaxies. II. M33}

\correspondingauthor{Yi Ren (任逸)}
\email{yiren@qlnu.edu.cn}

\author[0000-0003-3860-5286]{Yuxi Wang (王钰溪)}
\affiliation{Department of Astronomy, College of Physics and Electronic Engineering, Qilu Normal University, Jinan 250200, China}
\affiliation{Shandong Key Laboratory of Space Environment and Exploration Technology, China}

\author[0000-0003-1218-8699]{Yi Ren (任逸)}
\affiliation{Department of Astronomy, College of Physics and Electronic Engineering, Qilu Normal University, Jinan 250200, China}
\affiliation{Shandong Key Laboratory of Space Environment and Exploration Technology, China}

\author[0000-0003-3168-2617]{Biwei Jiang (姜碧沩)}
\affiliation{Institute for Frontiers in Astronomy and Astrophysics, Beijing Normal University, Beijing 102206, China}
\affiliation{School of Physics and Astronomy, Beijing Normal University, Beijing 100875, China}

\author[0000-0003-3168-2617]{Ming Yang (杨明)}
\affiliation{Key Laboratory of Space Astronomy and Technology, 
National Astronomical Observatories, Chinese Academy of Sciences, Beijing 100101, China}

\author[0009-0001-5020-4269]{Ying Li (李颖)}
\affiliation{Department of Astronomy, College of Physics and Electronic Engineering, Qilu Normal University, Jinan 250200, China}
\affiliation{Shandong Key Laboratory of Space Environment and Exploration Technology, China}



\begin{abstract}
	Star formation histories (SFHs) are essential for linking present-day structure to the processes that build galaxies.
	Based on near-infrared photometry from the United Kingdom Infra-Red Telescope, we construct the spatially resolved SFH of M33 over approximately 1~deg$^2$ ($\sim257~\mathrm{kpc}^{2}$, deprojected) for the past 13.2~Gyr by fitting observed and model color-magnitude diagrams (CMDs) of member stars, with angular resolution varying from $2-6^{\prime}$.
	The spatially resolved SFH map in this work covers about 6.8 times the PHATTER area, and this wider coverage enables us to quantify both the outer disk contribution to the global SFR and the radial dependence of SFH features.
	Over the past 100~Myr, the mean SFRs in this work are $0.090\pm0.009$~$M_{\odot}\,{\rm yr}^{-1}$ for $r\leq1$~kpc, $0.802\pm0.018$~$M_{\odot}\,{\rm yr}^{-1}$ for $r>1$~kpc within the PHATTER footprint, and $1.503\pm0.026$~$M_{\odot}\,{\rm yr}^{-1}$ for all regions. 
	For 100~Myr to 13.2~Gyr, the mean SFRs are $0.010\pm0.001$, $0.101\pm0.002$, and $0.019\pm0.001$~$M_{\odot}\,{\rm yr}^{-1}$ for $r\leq1$~kpc, $1<r\leq6$~kpc, and $r>6$~kpc, respectively.
	Compared with both PHATTER-based CMD fitting results and long period variable inversion results, our reconstruction shows differences in SFH amplitudes in some radial ranges, while the characteristic peak times are broadly consistent.
	Across different radial bins, the SFH also shows coordinated temporal variability, indicating synchronized evolution at different galactocentric radii. The common peak epochs may trace large-scale external perturbation and gas-accretion events in M33, followed by galaxy-wide modulation of star formation.
\end{abstract}

\keywords{Massive stars (732), Red supergiant stars (1375), Triangulum Galaxy (1712), Local Group (929), Stellar evolutionary models (2046), Star formation (1569)}


\section{Introduction} \label{sec:intro}

The star formation history (SFH) of a galaxy quantifies the time dependence of the star formation rate (SFR) as a function of lookback time.
Reconstructing the SFH of a galaxy clarifies the formation and evolutionary path \citep{2024ApJ...966...25R}, reveals when and how astrophysical processes influenced that evolution \citep{2022ApJ...934...76L}, and supports theoretically grounded inferences about events in the galaxy's past.
The Local Group (LG) contains more than 40 galaxies that span a wide range of morphologies, including spirals, irregulars, dwarf irregulars, dwarf spheroidals, and dwarf ellipticals, as well as a broad range of masses, luminosities, and metallicities. 
At the distances of the LG, individual stars can be resolved, allowing robust reconstructions of SFHs and making it an ideal laboratory for galaxy formation and evolution.

Earlier studies extensively investigated the SFHs of dwarf galaxies (e.g., \citealp{1989MNRAS.241..433F,1991AJ....102..951T,1996AJ....112.1438L,1996ApJ...462..684T,1997AJ....114.2514D,1997AJ....114.2527D,1997AJ....113.1001H,1998AJ....115.1869G,1999AJ....118.1657C,1999AJ....118.2229M,2000ApJ...531..804D,2001ApJ...559..225H,2003AJ....126..187D,2005AJ....129.2217B,2007ApJ...668..876Y,2009ApJ...699L..84S,2012ApJ...747..122C,2014ApJ...786...44S}).
However, differences in photometric data and analysis methods, including varied color-magnitude diagram (CMD) fitting algorithms, distinct data reduction procedures, and different stellar evolution libraries, make it difficult to compare results across studies.
\citet{2014ApJ...789..147W} provided a homogeneous Hubble Space Telescope analysis for 40 LG dwarf galaxies, enabling more direct comparisons across systems and morphological classes.
This comparative framework has subsequently been expanded by CMD based studies that quantified quenching in low-mass dwarfs \citep{2015ApJ...804..136W}, discussed fast/slow evolutionary pathways from deep CMDs \citep{2015ApJ...811L..18G}, and presented detailed SFHs for individual systems in the LG \citep{2019MNRAS.490.5538A,2025ApJ...979..205S}.
Related CMD matching work outside the LG has also grown rapidly, including the Legacy ExtraGalactic UV Survey dwarf galaxy series and recent spatially resolved analyses (e.g., \citealp{2018ApJ...856...62C,2018ApJ...857...63S,2019ApJ...887..112C,2024MNRAS.527.5339B}).
Building on this idea, in recent years, \citet[\citetalias{2024ApJ...966...25R} hereafter]{2024ApJ...966...25R} adopted a sample of pure member stars, from which foreground dwarfs were removed using a near-infrared (NIR) color-color diagram together with Gaia astrometry, to investigate the SFHs of ten LG dwarf galaxies. 
In the ten dwarf sample of \citetalias{2024ApJ...966...25R}, dwarf irregulars generally show increasing SFR toward recent times, whereas dwarf ellipticals show declining SFRs, with star formation in that dwarf elliptical subsample persisting until about 30~Myr ago.
In the broader LG context, resolved-SFH studies show substantial system-to-system diversity among dwarf irregulars, so peak SFR epochs are not universally located at the present time \citep[e.g.,][]{2014ApJ...789..147W,2015ApJ...811L..18G,2019MNRAS.490.5538A,2025ApJ...979..205S}. Many LG dwarf spheroidals are found to have quenched at much earlier lookback times \citep[e.g.,][]{2014ApJ...789..147W,2015ApJ...804..136W}.
Furthermore, from the SFH perspective, \citetalias{2024ApJ...966...25R} identified a possible interaction event in NGC 6822 whose timing is consistent with that implied by the kinematical timescale of the tidal arm \citep{2000ApJ...537L..95D,2022AJ....164...82P}.

Studies of larger galaxies have often relied on small fields across the disk to address questions about galaxy evolution, yet these limited fields make it difficult to resolve the temporal evolution of large-scale structures like spiral arms or bars \citep{2022ApJ...934...76L}. 
With the photometric data from the Panchromatic Hubble Andromeda Treasury (PHAT, \citealt{2012ApJS..200...18D, 2014ApJS..215....9W}), \citet{2015ApJ...805..183L} first derived the spatially resolved SFH for M31 by mapping recent star formation across roughly 9000 regions of about 100 pc on a side within a 0.5 deg$^2$ area in the northern third of M31's star-forming disk over the past $\sim$500~Myr, which was complemented by focusing on older stellar populations to obtain the ancient SFH \citep{2017ApJ...846..145W}.

The Triangulum Galaxy (M33) is the third most massive object in the LG after M31 and the Milky Way \citep{2000PASP..112..529V}. 
The nucleus of M33 is widely regarded as a nearby laboratory for studying starburst-like nuclear activity and episodic central star formation (e.g., \citealt{1999ApJ...519..165G,2002ApJ...569..204L,2002AJ....124.2023S,2011MNRAS.414.3394J}). 
The spatially resolved star formation of M33 has been studied with indicators such as FUV, H$\alpha$, and 24 $\mu$m emission (e.g., \citealt{2007A&A...476.1161V,2009A&A...493..453V, 2015A&A...578A...8B}). 
However, the recent work by \citet{2022ApJ...934...76L} suggested that the integrated measurements may be missing some star formation that the resolved stars are able to capture.
By dividing the Panchromatic Hubble Andromeda Treasury: Triangulum Extended Region (PHATTER) optical survey into 2005 regions and fitting color-magnitude diagrams (CMDs) for each region individually, \citet{2022ApJ...934...76L} measured the spatially resolved SFH of M33 within the PHATTER footprint, and found that the mean SFR over the last 100~Myr and the current SFR (over the last 10~Myr) are $0.32 \pm 0.02~M_{\odot}$ yr$^{-1}$ and $0.20 \pm 0.03~M_{\odot}$ yr$^{-1}$, respectively.
Using a complementary approach based on long-period variables (LPVs), \citet{2017MNRAS.464.2103J} derived a disk-wide SFH for M33 from UKIRT monitoring data. 
Recent PHATTER-based structural modeling of M33 also adopted an explicit age-metallicity prior and finite metallicity spread in synthetic-population modeling \citep{2023ApJ...957....3S}, providing additional context for SFH analyses that relax the single-metallicity assumption. 
Lately, \citet{2025MNRAS.543....1A} reported a possible subpopulation of stellar clusters on apparently retrograde orbits around M33. 
Given that the 3D velocities of M31 and M33 constrained by Gaia proper motions indicate that M33 is likely on its first infall into the M31 system rather than having undergone a prior close tidal encounter \citep{2019ApJ...872...24V}, the retrograde clusters are therefore interpreted as evidence for the accretion of one or more dwarf galaxies.
From a dynamical perspective, recent orbital and group-infall studies involving the M31/M33 environment (e.g., \citealt{2025ApJ...979..205S}) provide an important complementary framework for interpreting when external interactions may imprint features in resolved SFHs.

In summary, CMD modeling has successfully derived spatially resolved SFHs for well-resolved galaxies (e.g., M31 and M33) with coverage from multiple Hubble Space Telescope (HST) fields.
However, the limited coverage of HST motivates SFH reconstructions over wider fields.
In this work, we adopt the high-quality M33 member-star sample identified by \citet{2021ApJ...907...18R} and derive a spatially resolved SFH via CMD fitting over an area of 0.72 $\mathrm{deg}^2$, corresponding to a deprojected physical area of 257.45 $\mathrm{kpc}^2$. This coverage is about 6.8 times larger than the PHATTER footprint.
The details of the member star sample and method for measuring SFH are described in Sections \ref{sec:data} and \ref{sec:method}, respectively.
Section \ref{sec:re} presents the spatially resolved SFH derived in this work and the discussion.
Finally, the conclusions are summarized in Section \ref{sec:conclusion}.


\section{Data} \label{sec:data}

As discussed by \citet{2022ApJ...934...76L}, SFHs derived from resolved-star CMD fitting are more reliable than those based on integrated measurements.
However, the sample adopted by \citet{2022ApJ...934...76L} is limited to the PHATTER footprint, which covers only the central region of M33, motivating a broader, galaxy-wide sample to achieve a more comprehensive SFH.

In this work, we adopt a sample of M33 member stars identified by \citet{2021ApJ...907...18R} based on the NIR photometry from the Wide Field Camera (WFCAM) on the 3.8 m United Kingdom Infra-Red Telescope (UKIRT; \citealt{2013ASSP...37..229I}) to reconstruct the SFH of M33.
The sample contains approximately 200,000 member stars distributed across the entirety of M33, and it includes the most complete and pure catalogs of RSGs, AGBs, and RGBs available for M33 to date. CMD fitting with young tracers like RSGs and AGBs provides improved constraints on the recent SFH \citep{2024ApJ...966...25R} and serves as a common set of SFH indicators \citep{2021ApJ...910..127N,2021ApJ...923..164S,2023ApJ...942...33P,2023ApJ...948...63A}. A recent demonstration in M31 shows that AGB-based NIR CMD fitting can recover robust SFHs (with good agreement to optical-CMD results) even with of order $10^3$ AGB stars \citep{2025ApJ...995..135L}.

To characterize the data quality of the observed CMD used in this work, we summarize the completeness and photometric uncertainties in different color-magnitude bins in Table \ref{tab:comp_photerr_combined}.
The completeness values are estimated from the star-field simulations adopted in this study (see Section \ref{sec:mock cmds construction}), and are reported together with the corresponding mean photometric errors measured from the observed CMD.

\begin{deluxetable*}{lcccc}
\tablecaption{Global completeness and global mean photometric errors in $(J-K)_0$--$K_{0}$ bins.\label{tab:comp_photerr_combined}}
\tablehead{
\colhead{} & \colhead{$(J-K)_{0}=0.8$} & \colhead{$(J-K)_{0}=1.3$} & \colhead{$(J-K)_{0}=1.8$} & \colhead{$(J-K)_{0}=2.3$}
}
\startdata
\shortstack[c]{\mbox{}\\$K_{0}=13.5$\\\mbox{}} & \shortstack[c]{99.4\%\\0.010\\0.010} & \shortstack[c]{99.4\%\\0.010\\0.010} &  &  \\
\shortstack[c]{\mbox{}\\$K_{0}=14.5$\\\mbox{}} & \shortstack[c]{98.8\%\\0.010\\0.010} & \shortstack[c]{98.4\%\\0.010\\0.010} & \shortstack[c]{97.1\%\\0.012\\0.010} & \shortstack[c]{93.2\%\\0.010\\0.010} \\
\shortstack[c]{\mbox{}\\$K_{0}=15.5$\\\mbox{}} & \shortstack[c]{96.1\%\\0.012\\0.010} & \shortstack[c]{94.4\%\\0.014\\0.010} & \shortstack[c]{92.6\%\\0.022\\0.010} & \shortstack[c]{90.2\%\\0.031\\0.010} \\
\shortstack[c]{\mbox{}\\$K_{0}=16.5$\\\mbox{}} & \shortstack[c]{91.4\%\\0.020\\0.020} & \shortstack[c]{88.2\%\\0.030\\0.021} & \shortstack[c]{87.6\%\\0.040\\0.020} & \shortstack[c]{84.1\%\\0.057\\0.020} \\
\shortstack[c]{\mbox{}\\$K_{0}=17.5$\\\mbox{}} & \shortstack[c]{87.0\%\\0.043\\0.048} & \shortstack[c]{81.3\%\\0.066\\0.050} & \shortstack[c]{80.0\%\\0.096\\0.049} & \shortstack[c]{76.2\%\\0.134\\0.049} \\
\shortstack[c]{\mbox{}\\$K_{0}=18.5$\\\mbox{}} & \shortstack[c]{82.0\%\\0.088\\0.115} & \shortstack[c]{69.4\%\\0.123\\0.119} &  &  \\
\shortstack[c]{\mbox{}\\$K_{0}=19.5$\\\mbox{}} & \shortstack[c]{63.0\%\\0.161\\0.241} & \shortstack[c]{48.5\%\\0.234\\0.249} &  &  \\
\enddata
\tablecomments{In each cell, the three lines (top to bottom) are completeness, mean $J$-band error (mag), and mean $K$-band error (mag). In the $(J-K)_0$--$K_0$ grid, each bin is evaluated within $\pm0.2$ in both color and magnitude around its center.}
\end{deluxetable*}

Foreground contaminants are removed using the same criteria as \citet{2021ApJ...907...18R}. For M33, in the $J-H/H-K$ diagram, sources with $H-K<0.10$ mag are removed, and piecewise foreground dwarf/M33 (super)giant cuts are applied, with
$J-H < 2.837(H-K)+0.258$ for $0.10\le H-K\le 0.13$ mag, and $J-H < -1.441(H-K)^2+0.241(H-K)+0.620$ for $H-K>0.13$ mag.
In addition, $r-z/z-H$ cuts are applied with the M33 coefficients given in \citet[][Table~1]{2021ApJ...907...18R}, and Gaia astrometry is used to reject foreground stars using the same parallax/proper-motion thresholds as \citet[][Section~3.2]{2021ApJ...907...18R}. Compared with \citet{2021ApJ...907...18R}, we update the astrometric dataset from Gaia DR2 to Gaia DR3 in this work, which removes 4 additional sources. This small increment is expected because foreground cleaning is primarily driven by the $J-H/H-K$ criteria.

The observed data adopted in this work are NIR photometric data in $J$ (1.25 $\mu$m), $H$ (1.63 $\mu$m), and $K$ (2.20 $\mu$m) bands from UKIRT/WFCAM.
The $JHK$ magnitudes for stars in the sample are taken from \citet{2021ApJ...907...18R}, in which the measurements were carried out with the Cambridge Astronomical Survey Unit pipeline using \emph{imcore} for source detection, and the outputs were delivered as ASCII-format catalogs.


\section{Method} \label{sec:method}

The region toward M33 is first divided into subfields of 0.1$^{\circ}$ $\times$ 0.1$^{\circ}$, corresponding to a deprojected physical area of $\sim 3~\mathrm{kpc}^2$ at the distance of M33.
Subsequently, subfields containing more than 1,500 but fewer than 4,500 stars were further quartered, and those with at least 4,500 stars were divided into nine equal parts (3 $\times$ 3).
For each subfield, we constructed an observed CMD from the data and generated a mock CMD based on stellar evolutionary tracks with a star-field simulation.
By fitting the mock CMD to the observed CMD, we derived the SFH of each subfield, yielding a spatially resolved SFH map of M33.
The overall methodology in this work is consistent with \citetalias{2024ApJ...966...25R}, with a visual summary in Figure 1 of \citetalias{2024ApJ...966...25R}.

\subsection{Extinction Correction}\label{sec:extinction correction}
As mentioned in Section \ref{sec:data}, we adopted the photometric data in $J$, $H$, and $K$ bands from UKIRT/WFCAM. It is necessary to correct the extinction for the observed magnitudes to recover the intrinsic magnitudes.
Recently, \citet{universe12110316} extended the stellar-based extinction map within the PHATTER footprint \citep{2026AJ....171..326W} by calibrating the $A_V-$H\,\textsc{i} and $A_V-$total hydrogen relations in the overlap region, thereby producing the most extensive M33 extinction map to date. 
The resulting extinction map preserves the stellar-based extinction map within the PHATTER footprint at an angular resolution of 6$^{\prime\prime}$ and provides a resolution of 12$^{\prime\prime}$ outside the area covered by the stellar-based extinction map.
In this work, we adopt the latest extinction map of \citet{universe12110316} and the extinction curves derived by \citet{2019ApJ...877..116W} for the extinction correction within M33.
For the foreground MW extinction, we adopt a uniform extinction of $A_V = 0.186$ mag, consistent with previous studies (e.g., \citealt{2022ApJS..260...41W, 2026AJ....171..326W}), together with the extinction curves of \citet{2019ApJ...877..116W}.
The dereddened $(J-K)_0/K_0$ diagrams are then constructed for each subfield as the observed CMDs.

\subsection{Mock CMDs Construction}\label{sec:mock cmds construction}
Following \citetalias{2024ApJ...966...25R}, we first construct model CMDs for each subfield with the \emph{CMD} 3.9 web interface\footnote{\url{http://stev.oapd.inaf.it/cgi-bin/cmd}}, which provides theoretical intrinsic magnitudes in $J$, $H$, and $K$ bands based on PARSEC evolutionary tracks version 1.2S \citep{2014MNRAS.445.4287T, 2014MNRAS.444.2525C, 2015MNRAS.452.1068C} combined with COLIBRI S\_37 \citep{2020MNRAS.498.3283P}, COLIBRI S\_35 \citep{2019MNRAS.485.5666P}, and COLIBRI PR16 \citep{2013MNRAS.434..488M, 2016ApJ...822...73R}. 
Isochrones are sampled uniformly with a step of $\Delta \log t = 0.04$. 
For the treatment of circumstellar dust, 100\% silicate is adopted for M-type stars and 100\% amorphous carbon for C-type stars \citep{2006AandA...448..181G}.
For other parameters, we adopt the default values provided by the CMD 3.9 web interface.

For the metallicity, we adopt the [M/H] distribution of M33 derived by \citet{2025AJ....170....2L}, constraining the values to $-1.0 \le {\rm [M/H]} \le 0.0$. \citet{2025AJ....170....2L} divided M33 into spatial regions using an adaptive Voronoi-binning method based on the approach of \citet{2018ApJ...858...12H} and derived the metallicity distribution of each region from the TRGB color. 

To avoid the single-metallicity assumption in each spatial bin, we adopt an age-dependent metallicity prescription anchored to the TRGB metallicity of each subregion.

The TRGB-based value is treated as the anchor for the 3--6 Gyr population, and age-dependent offsets are applied to other ages:
$\Delta{\rm [M/H]}=+0.20$ for $t<0.3$ Gyr,
$+0.15$ for $0.3\le t<1$ Gyr,
$+0.05$ for $1\le t<3$ Gyr,
$0.00$ for $3\le t<6$ Gyr,
and $-0.20$ for $6\le t\le10$ Gyr.
Consequently, the age-dependent mean metallicity adopted in this work $\mu_{\rm [M/H]}$ is given by the TRGB-based metallicity combined with an age-dependent metallicity offset.
This range is within the empirical range reported for M33. For example, \citet{2015MNRAS.451.3400B} found that clusters younger than $\sim$300 Myr have typical metallicity around ${\rm [M/H]}\sim-0.2$, while older clusters are progressively more metal poor and show larger scatter.
In outer-disk CMD analyses, \citet{2007AJ....133.1138B} modeled populations over ${\rm [M/H]}\approx-1.7$ to $-0.2$ and obtained lower mean metallicities at older epochs than at younger epochs, again indicating a several-tenths-dex enrichment from old to young populations.
Therefore, the adopted metallicity range (0.40 dex between old and young bins) is conservative and lies within reported values for M33.

For the five age intervals above, we introduce dispersions $\sigma_{\rm [M/H]} = 0.10, 0.12, 0.15, 0.18, 0.25$ dex at the age-dependent mean metallicity. 
In each interval, we sample five metallicity nodes around the mean value and assign Gaussian weights centered on that median, so nodes closer to the mean carry more weight.
The sampled metallicities are rounded to 0.1 dex, limited to $-2.0\le{\rm [M/H]}\le0.3$, and mapped to the nearest available Padova metallicity grid values. These values are also consistent with observations.
\citet{2015MNRAS.451.3400B} reported observed dispersions of $\sim0.17$--$0.31$ dex across age groups and inferred intrinsic spread up to $\sim0.25$ dex. Hence, our age-dependent $\sigma_{\rm [M/H]}$ (young narrow, old broader) is within the empirically allowed range. After this mapping, all metallicity weights are renormalized so that the total SFH in each age bin is preserved.

The initial model CMDs are idealized, with all sources detected and no photometric errors.
To account for the dispersion in the observed CMDs due to photometric uncertainties and the incompleteness arising from detection limits, we perform star-field simulations for each subfield as described in \citetalias{2024ApJ...966...25R} to derive mock CMDs. 

To mitigate the under-sampling of bright (massive, young) stars in the mock CMD, we construct the input catalog for star-field simulation using a uniformizing resampling on the base CMD grid before the simulation step.
The key issue is that, under a given initial SFH and IMF, some high-mass isochrone points have expected source counts far below one, so they can be entirely missed in a direct input catalog construction.
We therefore enforce at least one realized entry per isochrone point, and then regularize the sampling density across CMD bins.

Specifically, on the $0.05\times0.05$ mag CMD grid, a constant target sampling level $n_{\rm tar}$ is adopted for all bins.
Let $c$ be the total number of sources in a CMD bin (summed over all isochrones).
Each source in that bin is assigned the same integer replication factor $s=\max\{1,\mathrm{round}(n_{\rm tar}/c)\}.$
This procedure increases the raw number of catalog entries in sparsely populated bins while keeping sources in the same bin treated identically.

To preserve the original SFR and IMF expectation, each realized sample is assigned a correction weight.
For an isochrone point, if $N_{\rm exp}$ is its expected count from the initial SFR and IMF and $N_{\rm real}$ is the number of realized entries after resampling, then $\mathrm{Source\_Ratio}\equiv \omega=\frac{N_{\rm exp}}{N_{\rm real}}$ (in the uniform replication case within a bin, this is equivalent to $\omega\propto 1/s$).
Hence, when constructing the mock CMD Hess diagram, simulated stars contribute $\omega_i$ rather than unit weight.
Therefore, the effective counts remain consistent with the original SFR and IMF expectation, while the loss of bright young tracers due to discrete sampling is strongly reduced.

These same weights are propagated to the template construction used in CMD fitting (i.e., in $\mathrm{ISO}_{i,j}$), so the fitted SFH is constrained by effective weighted counts rather than raw replicated counts.

\subsection{CMD Fitting and SFH Determination}\label{sec:cmd fitting and sfh determination}

For each subfield, the observed and mock CMDs are binned into a Hess diagram with a 0.05 \(\times\) 0.05 mag grid. 
In addition, we build a three-level CMD pyramid by downsampling the base grid via non-overlapping 2 \(\times\) 2 block sums, yielding effective grids of 0.10 \(\times\) 0.10 and 0.20 \(\times\) 0.20 mag (levels \(s=1,2\)) while the original grid is \(s=0\).

The model star count in the \(i\)th bin is written as a linear combination of isochrone templates,
\begin{equation}
    N_{M_i} = \sum \limits_{j} r_{j} \, {\rm ISO}_{i,j},
	\label{eq:NM}
\end{equation}
where \(r_j\) is the non-negative scale factor for the \(j\)th isochrone. 
Operationally, \({\rm ISO}_{i,j}\) is estimated from the uniformly resampled input catalog by histogramming simulated stars into bin \(i\) with the per-sample weights \(\omega\).

For each subfield, given the observed star count \(N_{D_i}\), we jointly determine the best-fitting isochrone parameters and the non-negative scales \(r_j\) by minimizing the Poisson statistic \citep{2012ApJ...751...60D} defined as 
\begin{equation}
    \chi^2 = 2\sum \limits_{i} \Big( N_{M_i} - N_{D_i} + N_{D_i} \ln\frac{N_{D_i}}{N_{M_i}} \Big).
	\label{eq:chi2}
\end{equation}
To reduce the influence of photometric errors that affect the base-grid bins (i.e., the finest-resolution bins) on the CMD fitting and thereby improve robustness, we evaluate the same Poisson objective on a three-level pyramid and minimize a weighted sum across scales. 
Let \(N^{(s)}_{D,i}\) and \(N^{(s)}_{M,i}\) denote the data and model counts at pyramid level \(s\in\{0,1,2\}\), obtained by applying the same 2\(\times\)2 block-sum downsampling operator to the base Hess diagrams (thus preserving Poisson statistics). 
With fixed weights \(w^{(0)}=0.5\), \(w^{(1)}=0.2\), and \(w^{(2)}=0.2\), the multi-scale objective is
\begin{equation}
    \chi^2_{\mathrm{pyr}} \;=\; 2\sum_{s=0}^{2} w^{(s)} \sum_{i} \Big( N^{(s)}_{M,i} - N^{(s)}_{D,i} + N^{(s)}_{D,i} \ln \frac{N^{(s)}_{D,i}}{N^{(s)}_{M,i}} \Big),
    \label{eq:chi2_pyr}
\end{equation}
and the fit is performed by minimizing \(\chi^2_{\mathrm{pyr}}\) with respect to the isochrone parameters and the non-negative coefficients \(r_j\).

The SFH for each subfield toward M33 is then calculated as 
\begin{equation}
    {\rm SFR}(t) = r_j \times M_{\rm ini}/\big(t \times \Delta{\rm log}\,t \times \ln 10\big),
	\label{eq:SFH}
\end{equation}
where \(t\) and \(M_{\rm ini}\) are the age and the initial total mass associated with the isochrone, and \(\Delta {\rm log}\,t\) is the logarithmic age-bin width.

\begin{figure}
	\centering
	\includegraphics[width=0.7\columnwidth]{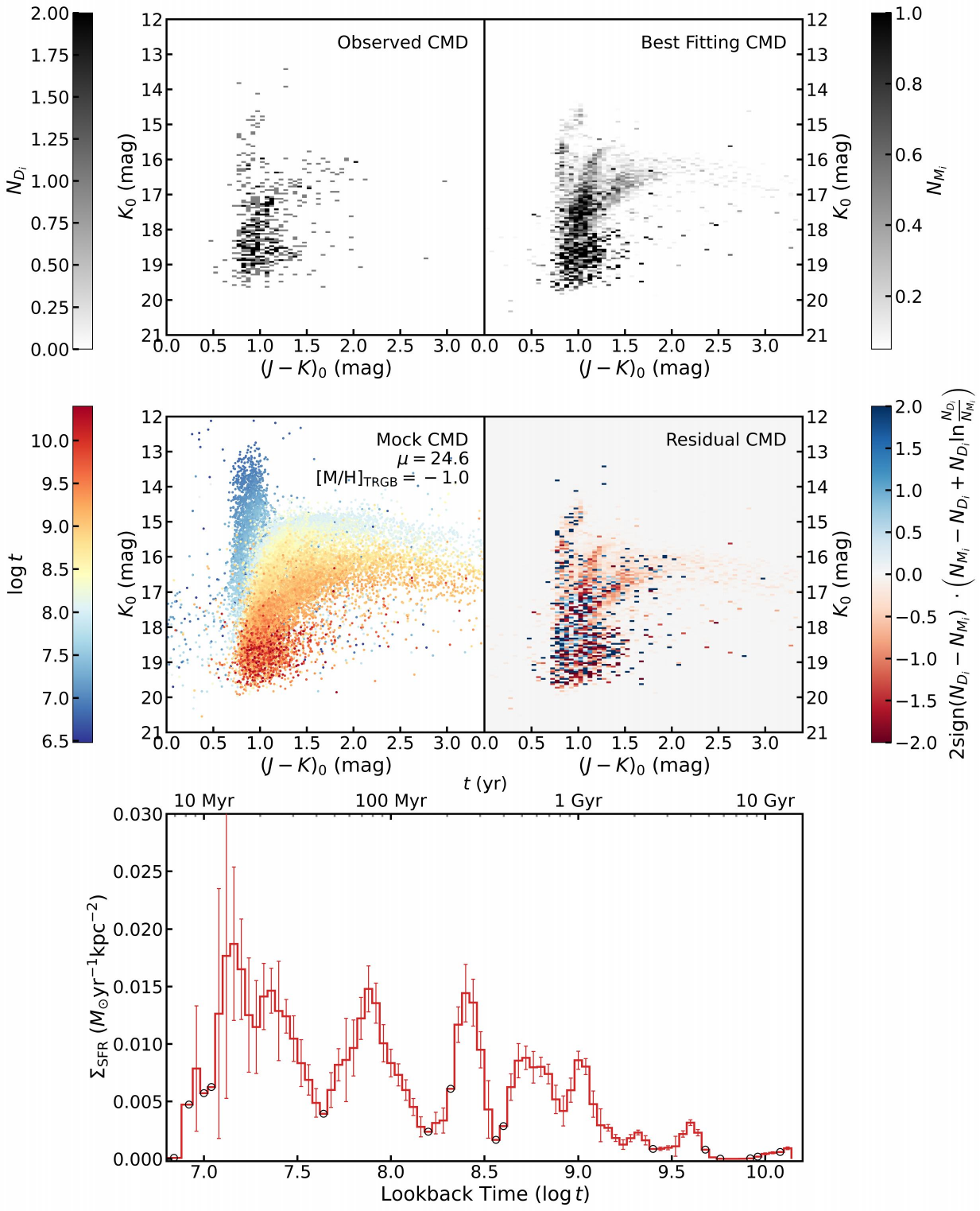}
    \caption{An example fitting process and result for the subfield centered at R.A. = 23.425$^{\circ}$ and Decl.= 30.375$^{\circ}$, covering $3^{\prime} \times 3^{\prime}$.
	The upper left and the upper right panels show the observed CMD and the best-fitting CMD, respectively, with the residual distribution presented in the middle right panel.
	The mock CMD with distance modulus $\mu = 24.6$ \citep{2007Natur.449..872O} and metallicity $\mathrm{[M/H]}_\mathrm{TRGB} = -1$ \citep{2025AJ....170....2L} is displayed in the middle left panel.
	We finally derive the recovered SFH for this subfield, as shown in the lower panel, including a histogram of the best-fitting SFR in each time interval with associated uncertainties, where black open circles indicate time bins with high uncertainties. 
    Note that the Hess-bin values in the best-fitting CMD can be fractional because the input catalog is constructed using the uniformized resampling with per-sample weights $\omega=1/s$, consequently, the best-fitting CMD displays expected counts rather than raw integer tallies, consistent with the weighted Hess construction described above.}
    \label{fig:method}
\end{figure}

We select the subfield centered at R.A. = 23.425$^{\circ}$, Decl.= 30.375$^{\circ}$ as a representative example to illustrate the CMD fitting process and result. 
As shown in Figure \ref{fig:method}, the observed, best-fitting, mock CMDs for this subfield are presented together with the corresponding residual distribution, as well as the SFR surface density as a function of lookback time.

Compared with \citetalias{2024ApJ...966...25R}, the present work is distinguished by the following main differences.
In CMD construction, the single metallicity assumption is replaced by an age-metallicity relation anchored to the TRGB-based metallicity of each subregion, together with a finite metallicity spread at fixed age. A uniformizing sampling strategy is also applied to improve sampling homogeneity across sparse and dense CMD regions, while effective source counts are preserved through per-source weights. 
In CMD fitting, a multi-level fitting scheme is adopted so that sensitivity to the adopted CMD bin size is reduced.
Scientifically, whereas only a galaxy-integrated (global) SFH was recovered in \citetalias{2024ApJ...966...25R}, a spatially resolved SFH is derived here, so that the temporal evolution of different structural components and radial zones across M33 can be traced.

\section{SFH of M33} \label{sec:re}

\subsection{Spatially Resolved SFH of M33} \label{sec:sfh_map}
\begin{figure*}
	\centering
	\includegraphics[width=1.1\columnwidth]{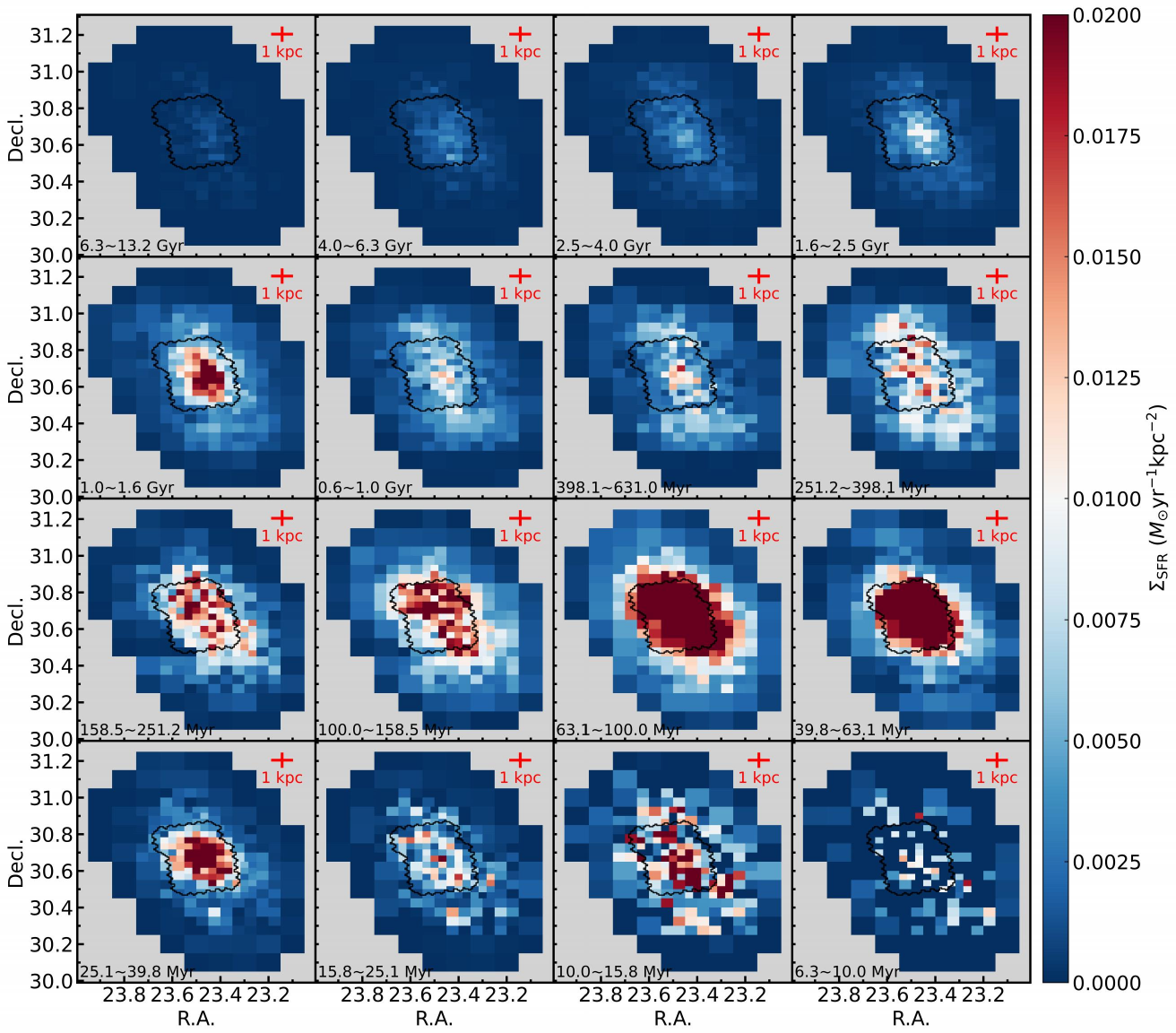}
    \caption{Spatially resolved SFR distribution of M33 in successive lookback time bins.
	The black rectangles outline the PHATTER footprint. A deprojected 1 kpc spatial scale marker is shown in the upper-right corner of each panel, the angular conversion is computed at the M33 center.}
    \label{fig:sfr}
\end{figure*}

We divide the 10~Gyr lookback interval into 16 logarithmically spaced time bins, and the oldest bin is additionally extended to $\log t=10.12$ ($\sim 13.2$~Gyr). The resulting spatially resolved SFR distributions of M33 across approximately 1~deg$^2$ ($\sim257~\mathrm{kpc}^{2}$, deprojected) are shown in Figure~\ref{fig:sfr}.
The angular resolution of each map varies from approximately $2-6^\prime$, depending on the stellar density in each spatial bin as described in Section \ref{sec:method}.
The time-sliced maps reveal galaxy-wide temporal variability in star formation, while consistently showing a central peak and a radial fall-off in absolute SFR.
At early times ($t_{\rm lookback} \gtrsim 2.5$~Gyr), the disk shows little detectable star formation, with only weak activity emerging in the nuclear region. 
From $\sim2.5$~Gyr to $\sim1$~Gyr ago, star formation rises across a broad radial range and reaches the first major peak in the lookback time slice at $\sim1.6$--$1.0$~Gyr, with the enhancement being most pronounced in the central region of M33.
A second enhancement emerges in the lookback time slice at $\sim631$--$398$~Myr, reaches its maximum in the lookback time slice at $\sim100$--$63$~Myr, and is followed by an additional younger peak in the lookback time slice at $\sim16$--$10$~Myr.

\begin{figure*}
	\centering
	\includegraphics[width=1.1\columnwidth]{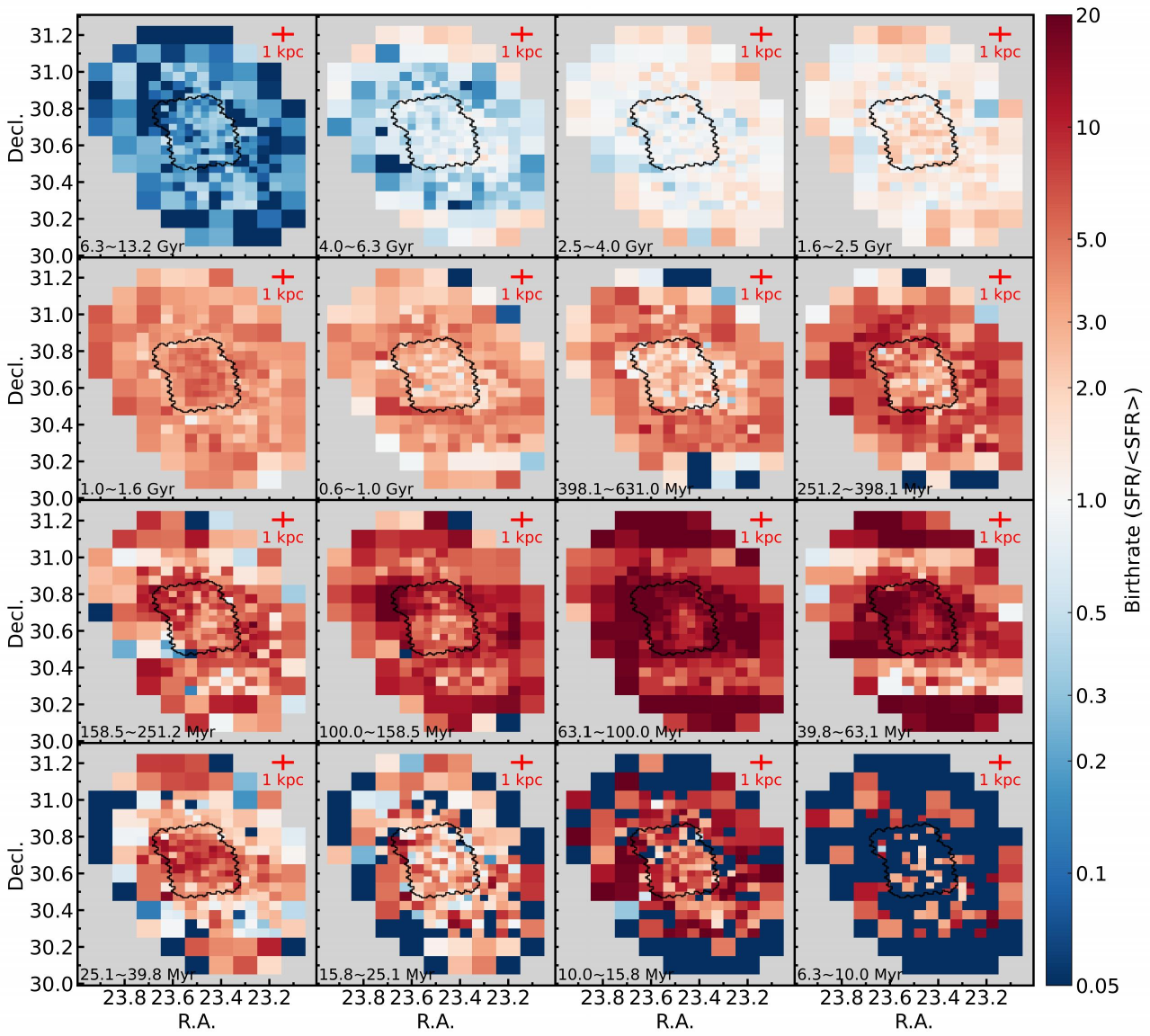}
    \caption{Spatial evolution of the birthrates across M33.
	The birthrate is defined as the SFR at a given epoch divided by the long-term mean SFR over the past 13.2~Gyr, where the long-term mean is computed as a time-weighted average (i.e., based on formed total stellar mass over the corresponding time interval).
	Cool (blue) and warm (red) colors indicate birthrates below and above the long-term mean, respectively.
	The black rectangle outlines the PHATTER footprint. A deprojected 1 kpc spatial scale marker is shown in the upper-right corner of each panel, the angular conversion is computed at the M33 center.
	}
    \label{fig:br}
\end{figure*}

As a complement to Figure~\ref{fig:sfr}, Figure~\ref{fig:br} presents the birthrates, defined as the SFR at a given epoch divided by the time-averaged SFR over the entire 13.2~Gyr baseline, over the same 16 logarithmically spaced time intervals as Figure~\ref{fig:sfr}.
The colormap is defined such that white marks ${\rm SFR}/ \langle{\rm SFR}\rangle = 1$ (the interval-averaged SFR equals the 13.2~Gyr average), while blue and red indicate ${\rm SFR}/ \langle{\rm SFR}\rangle < 1$ (below the long-term mean) and ${\rm SFR}/ \langle{\rm SFR}\rangle > 1$, respectively, highlighting intervals and regions of elevated activity relative to the long-term average.
The maps show that M33 enters a phase of elevated birthrate at $t_{\rm lookback} \approx 2.5$~Gyr.
Across the key lookback-time slices identified from the SFR maps (the $\sim1.6$--$1.0$~Gyr peak slice, the $\sim100$--$63$~Myr peak slice, and the $\sim16$--$10$~Myr young peak slice), elevated birthrates are found over broad radial ranges rather than being confined to the center, although in the $\sim16$--$10$~Myr slice the outermost disk is comparatively inactive.
Across most bins, the radial pattern is relatively uniform, with only small scattered patches within individual bins.
Together with Figure~\ref{fig:sfr}, this confirms that the major SFH features reflect coordinated galaxy-wide activity, while preserving the central-to-outer amplitude gradient in absolute SFR.

Compared with the SFH constructed by \citet{2022ApJ...934...76L}, which resolves features such as the spiral structure and the inner bar-like region, the SFH distributions derived in this work have lower spatial resolution but substantially broader coverage, extending beyond the PHATTER footprint into the outer disk.
Although M33 is a spiral galaxy, the nuclear region is often treated as a nearby starburst-like environment, so the disk and the nucleus likely sit in different interstellar conditions.
With a similar CMD-fitting methodology, we recover the SFH of the outer disk, providing coverage that complements the higher-resolution, inner-disk view of \citet{2022ApJ...934...76L}.
In this work, we identify two prominent galaxy-wide rises in star formation: an earlier episode that begins at $t_{\rm lookback}\approx2.5$ Gyr and reaches a peak at around 1 Gyr ago, and a later episode that starts at about 600 Myr ago and peaks near 70 Myr ago.
Although the nucleus forms stars faster than the disk by factors of a few, the birthrate ${\rm SFR}/ \langle{\rm SFR}\rangle$ reaches similar levels at all radii during the elevated phase. 
As a result, both the nucleus and the disk brighten by comparable factors relative to the 13.2 Gyr means, indicating that the episode involves the whole galaxy rather than being confined to the inner regions.
Observational studies have shown that M33 contains substantial H\,\textsc{i} beyond the main star-forming disk \citep{2009ApJ...703.1486P}.
Dynamical interaction models have proposed M31-M33 interaction and gas-transfer scenarios with lookback times of $\sim$1--3~Gyr \citep{2009Natur.461...66M,2018ApJ...864...34S}, and show that such encounters can induce tidal torques and large-scale gas redistribution across the disk \citep{2018ApJ...864...34S}.
Recent PHATTER-based structural analyses further support a galaxy-wide disturbed context consistent with this interaction-driven picture \citep{2023ApJ...957....3S}.
In such a framework, gas surface density and pressure can be modified over large portions of the disk, rather than only in the nucleus, thereby producing system-wide variations in star-formation conditions.

For the recent enhancement episode, the observed features are consistent with a multi-scale star formation framework in which a short timescale triggering component from local cloud and feedback cycling is superposed on a large scale background set by galaxy-wide gas structure \citep{2014MNRAS.439.3239K,2018MNRAS.479.1866K,2018ApJ...861....4S,2020MNRAS.493.2872C}.

\subsection{Global SFH of M33}

\begin{figure*}
	\centering
	\includegraphics[width=0.95\columnwidth]{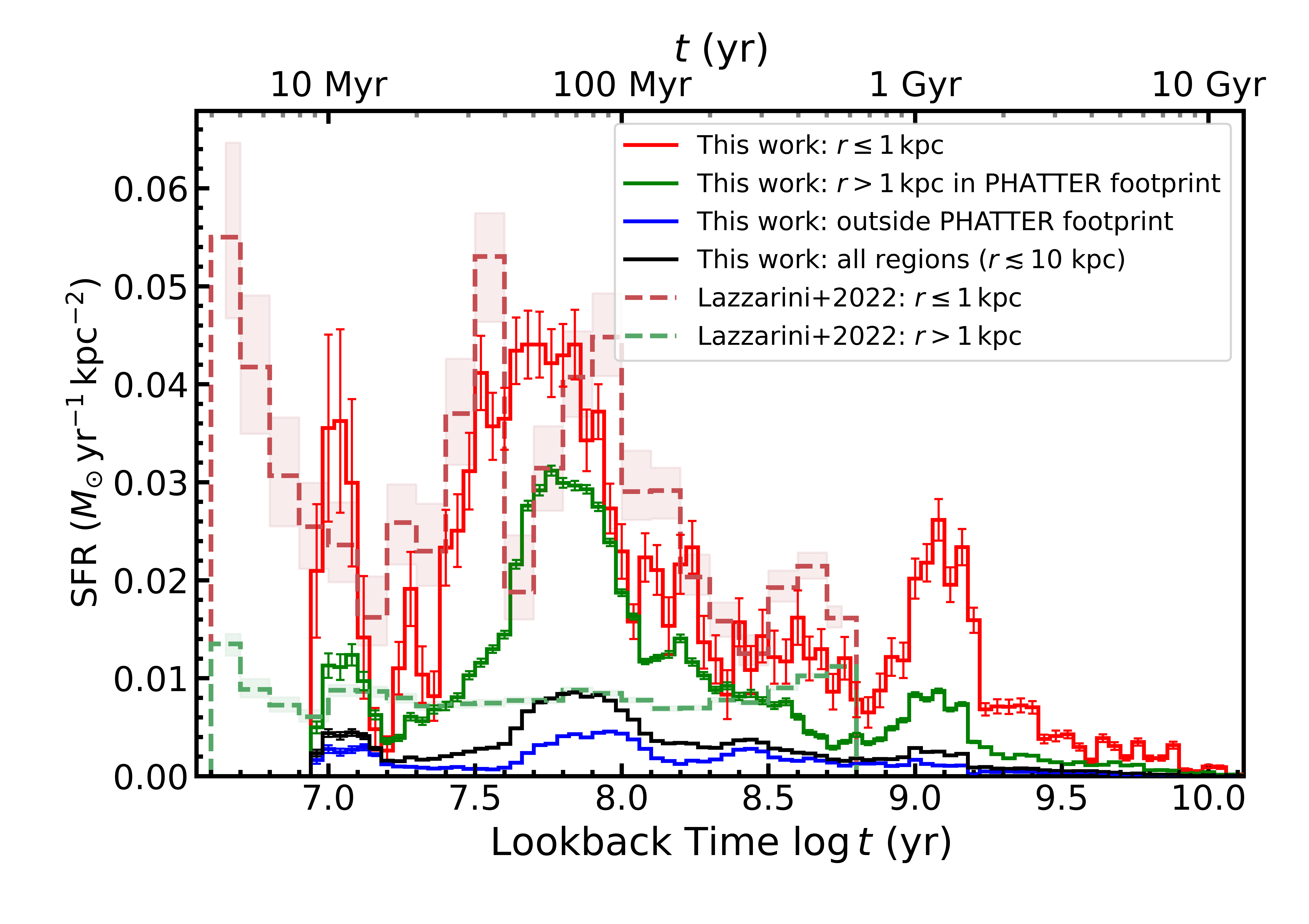}
    \caption{Global and regional SFRs of M33 over the past 13.2 Gyr as a function of lookback time.
	Solid curves show this work for four region definitions: $r\leq1$~kpc (red), $r>1$~kpc within the PHATTER footprint (green), outside the PHATTER footprint (blue), and all regions in our map (black, extending to $r\lesssim10$~kpc in deprojected radius).
	Dashed curves show the \citet{2022ApJ...934...76L} results for $r\leq1$~kpc and $r>1$~kpc.
	For this work, error bars follow the same plotting convention as Figure \ref{fig:method}, for \citet{2022ApJ...934...76L}, the shaded bands indicate the reported 1$\sigma$ uncertainties.
	The \citet{2022ApJ...934...76L} $r\leq1$ and $r>1$~kpc curves are reconstructed from their original region-by-region catalog using each region's four-corner footprint geometry and the same M33 deprojection parameters adopted in this work.}
    \label{fig:com}
\end{figure*}

We combine the SFHs of all spatial bins in each time interval to build the global SFR over the past 13.2 Gyr as a function of lookback time, shown as the black solid curve in Figure~\ref{fig:com}. 
For comparison within this work, the map is further divided into three subsets, and the SFH is computed for each subset: $r\leq1$ kpc (red), $r>1$ kpc within the PHATTER footprint (green), and regions outside the PHATTER footprint (blue), as shown in Figure \ref{fig:com}.

The first major peak appears at a lookback time of $\sim1$ Gyr, with a peak SFR of $\sim0.003~M_{\odot}\,{\rm yr}^{-1}\,{\rm kpc}^{-2}$, and begins at approximately 2--3 Gyr ago.
A second broad enhancement is present around $\sim60$ Myr, with a peak SFR of $\sim0.009~M_{\odot}\,{\rm yr}^{-1}\,{\rm kpc}^{-2}$, starting at about 500 Myr ago.
A third recent peak is seen at $\sim10$ Myr, where the SFR reaches $\sim0.004~M_{\odot}\,{\rm yr}^{-1}\,{\rm kpc}^{-2}$.

In particular, the $\sim1$ Gyr peak (starting at $\sim2$--3~Gyr ago) and the $\sim60$~Myr peak (starting at $\sim500$ Myr ago) are broadly consistent with previous evidence for intermediate-age and recent central star-formation episodes in M33, including $\sim$40 Myr and $\sim$1 Gyr components in the nuclear cluster \citep{2002ApJ...569..204L}, bursts at $\sim$0.5 and $\sim$2 Gyr in the central region \citep{2002AJ....124.2023S}, and LPV-based central-SFH enhancements at $\sim$100 Myr \citep{2017MNRAS.464.2103J}.
When the SFHs are examined in different radial subsets, the same major temporal features are recovered across regions.
Although the absolute SFR amplitudes differ among regions, their SFHs show coordinated temporal variability. Possible physical interpretations of this near-synchronous behavior are discussed in Section \ref{sec:sfh_map}.

Compared with \citet{2022ApJ...934...76L}, our $r<1$ kpc SFH agrees well within the common lookback time range. Both show a pronounced recent peak at $\sim$30--70 Myr, with the rise beginning at $\sim$200--500 Myr ago.
For the common outer region ($r>1$ kpc within the PHATTER footprint), the $\sim$60 Myr peak appears much more prominent in our measurement than in \citet{2022ApJ...934...76L}. In fact, \citet{2022ApJ...934...76L} presented the SFH on a linear timescale over the past $\sim500$ Myr and reported two peaks within the last 100 Myr, at $\sim$5--10 Myr and $\sim$70--100 Myr.
Although differences in peak amplitude are present, these timescales are highly consistent with our inferred recent peaks, including the $\sim$10 Myr feature in our result.

We further compare our results with LPV-inversion SFH studies based on near-infrared stellar samples, in particular \citet{2011MNRAS.414.3394J} and \citet{2017MNRAS.464.2103J}.

For the central region of M33, our SFH is broadly consistent with \citet{2011MNRAS.414.3394J} over lookback times from 13.2 to 5 Gyr. Because \citet{2011MNRAS.414.3394J} did not provide comparable SFH at the youngest ages, a detailed comparison of the most recent SFH is not performed. Compared with \citet{2017MNRAS.464.2103J}, a recent SFR enhancement is recovered in both studies (with broader time binning in LPV-based result, around $\sim$100 Myr), consistent with our recent peak timing.
However, over 6--4 Gyr ago, \citet{2017MNRAS.464.2103J} reports values up to about an order of magnitude higher than ours. 
For the age-offset itself, the effect may be the one explicitly noted by \citet{2017MNRAS.464.2103J}, the lower angular resolution of WFCAM can introduce incompleteness and blending, making stars appear brighter (hence younger) and shifting SFH features in lookback time. 
They therefore cautioned that the 6--4 Gyr ago feature may not be robust and could move to older ages. On a logarithmic time grid, shifting a feature toward more recent lookback times places the same formed stellar mass into narrower time intervals, which yields a higher inferred SFR. On the other hand, differences in how LPV-lifetime and incompleteness corrections are applied may also affect the absolute SFR normalization, for example, \citet{2017MNRAS.464.2103J} applies an explicit global correction (factor of 7), whereas \citet{2011MNRAS.414.3394J} does not adopt the same correction scheme.

\begin{figure*}
	\centering
	\includegraphics[width=0.95\columnwidth]{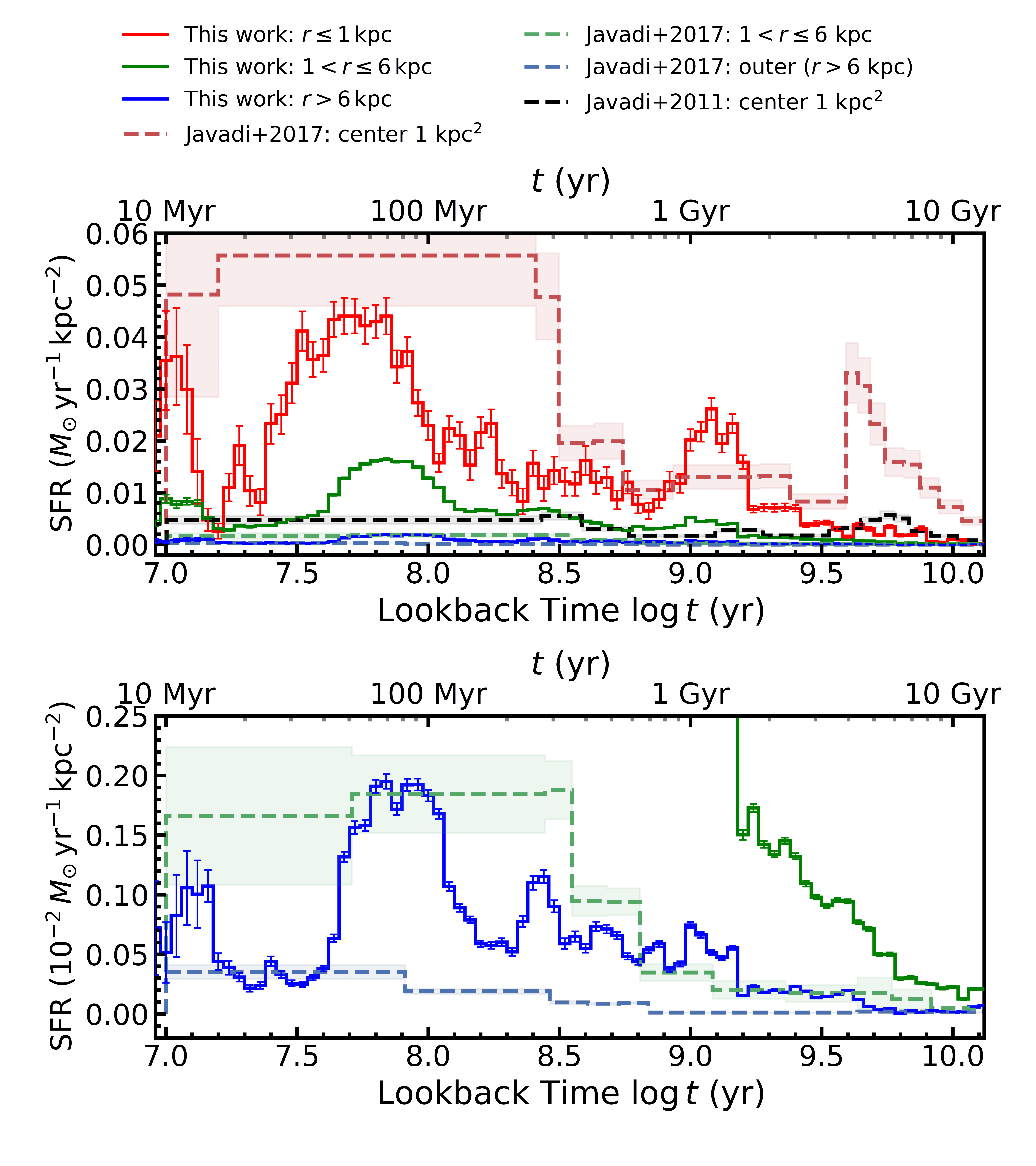}
    \caption{Radially resolved SFHs of M33 from this work and LPV-based literature comparisons. In the upper panel, solid curves show this work for three deprojected radial bins: $r\leq1$~kpc (red), $1<r\leq6$~kpc (green), and $r>6$~kpc (blue). Dashed curves show \citet{2017MNRAS.464.2103J} for the center, inner, and outer regions, and \citet{2011MNRAS.414.3394J} for the central 1~kpc$^2$ region (black dashed). In the lower panel, only the $1<r\leq6$~kpc and $r>6$~kpc bins are shown with the same line styles as in the upper panel, but zoomed in to emphasize low-SFR structure. For this work, error bars follow the same plotting convention as Figure~\ref{fig:com}.}
    \label{fig:com_Javadi}
\end{figure*}

For the outer regions of M33 ($1<r\leq6$ kpc and $r>6$ kpc), the results of \citet{2017MNRAS.464.2103J} also indicate a peak at $\sim100$ Myr ago (see the lower panel of Figure \ref{fig:com_Javadi}), which is consistent in timescale with our result. However, in amplitude, our peak is higher by a factor of a few up to $\sim10$. This discrepancy may partly arise from time-resolution effects, compared with our SFH, \citet{2017MNRAS.464.2103J} uses broader recent time bins, which can smooth the inferred peak SFR when converting formed mass into SFR. In addition, the difference may also be allowed by differences in model versions and in the adopted assumptions about the metallicity gradient of M33, as suggested by the relative pulsation-duration and birth-mass relations in \citet{2017MNRAS.464.2103J} and \citet{2026ApJ..1012...11K}.

As an independent tracer, the high-mass X-ray binaries age distribution in M33 shows preferred recent timescales at $<5$ Myr and $\sim40$ Myr \citep{2018MNRAS.479.3526G}. 
When split at $r=3$ kpc, the inner and outer candidate samples do not show a statistically significant difference in the current data, consistent with recent massive-star formation episodes that are not confined to only one radial zone.

A quantitative comparison is summarized in Tables~\ref{tab:mean_sfr_100myr} and \ref{tab:mean_sfr_100myr_13gyr}. Over the past 100 Myr, the central ($r\leq1$ kpc) mean SFR is broadly consistent with \citet{2022ApJ...934...76L} within uncertainties ($\sim1.4\sigma$), whereas the differences outside the central kpc are statistically significant, our $r>1$ kpc value is higher by a factor of $\sim3.5$, and the all-region value is higher than the D25-scaled reference by a factor of $\sim1.9$.
One factor that can naturally produce such discrepancies is spatial resolution.
Analysis in this work operates at a lower spatial scale, which cannot fully disentangle spiral arms or the central bar.
As a result, localized features in the SFH are partially smoothed and the contrasts reduced, likely accounting for part of the differences with \citet{2022ApJ...934...76L} at specific lookback times, as they resolve smaller-scale structure within the PHATTER footprint.
A further contributor is the difference in tracers.
Our sample contains only evolved stars, while the PHATTER SFHs in \citet{2022ApJ...934...76L} are constrained mainly by main-sequence and young He-burning stars, leading to different sensitivities to the SFR at different epochs. In addition, for the SFR at a given epoch, whether it is constrained using evolved stars or main-sequence stars, additional uncertainties are introduced by the choice of stellar-evolution models and their inherent systematics (e.g., uncertainties in the treatment of mass-loss rates).

For 100 Myr to 13.2 Gyr, relative to \citet{2017MNRAS.464.2103J}, our central bin is lower (factor $\sim0.24$), while the outer bins are higher (factors $\sim5.1$ for $1<r\leq6$ kpc and $\sim1.9$ for $r>6$ kpc), with all offsets significant at $>4\sigma$. The likely origins of these radial- and LPV-lifetime dependent offsets are discussed above.

\begin{deluxetable*}{llc}
\caption{Average SFR over the past 100 Myr.\label{tab:mean_sfr_100myr}}
\tablehead{
\colhead{Source} & \colhead{Region} & \colhead{Past 100 Myr ($M_{\odot}\,\mathrm{yr}^{-1}$)}
}
\startdata
This work & $r\leq1$ kpc & 0.090 $\pm$ 0.009 \\
This work & $r>1$ kpc in PHATTER & 0.802 $\pm$ 0.018 \\
This work & all regions & 1.503 $\pm$ 0.026 \\
\citet{2022ApJ...934...76L} & $r\leq1$ kpc & 0.113 $\pm$ 0.014 \\
\citet{2022ApJ...934...76L} & $r>1$ kpc & 0.231 $\pm$ 0.010 \\
\citet{2022ApJ...934...76L} & D25 area of M33 & 0.796 $\pm$ 0.041 \\
\enddata
\end{deluxetable*}

\begin{deluxetable*}{llc}
\caption{Average SFR over 100 Myr to 13.2 Gyr (excluding the most recent 100 Myr).\label{tab:mean_sfr_100myr_13gyr}}
\tablehead{
\colhead{Source} & \colhead{Region} & \colhead{100 Myr to 13.2 Gyr ($M_{\odot}\,\mathrm{yr}^{-1}$)}
}
\startdata
This work & $r\leq1$ kpc & 0.010 $\pm$ 0.001 \\
This work & $1<r\leq6$ kpc & 0.101 $\pm$ 0.002 \\
This work & $r>6$ kpc & 0.019 $\pm$ 0.001 \\
\citet{2017MNRAS.464.2103J} & $^a$$r\leq1$ kpc & 0.041 $\pm$ 0.007 \\
\citet{2017MNRAS.464.2103J} & $1<r\leq6$ kpc & 0.020 $\pm$ 0.008 \\
\citet{2017MNRAS.464.2103J} & $r>6$ kpc & 0.010 $\pm$ 0.001 \\
\enddata
\tablecomments{$^a$The SFR value is area-scaled from their reported central 1 kpc$^2$ SFH.}
\end{deluxetable*}

As discussed above, the galaxy-wide SFH enhancement in M33 could be linked to a past passage with M31, here we assess which triggering scenarios remain plausible under current dynamical constraints.

While interaction and gas-transfer models can reproduce activity on $\sim$1--3~Gyr timescales \citep{2009Natur.461...66M,2018ApJ...864...34S}, recent dynamical studies provide complementary perspectives on the M31-M33 system.

\citet{2025ApJ...985..121P} present updated M31-M33 orbital constraints and also quantify how M33 influences the inferred M31 satellite-orbit framework. The allowed solutions largely favor first infall, while prior-passage cases are explored on several-Gyr lookback timescales with typical closest approaches of order $\gtrsim 100$ kpc, which weakens the case for a strong interaction.
From a satellite-dynamics perspective, \citet{2026ApJ...999..174P} use 6D constraints for M31 satellites associated with the M33 environment and discuss encounter and group-infall channels on $\sim$1--2 Gyr timescales, supporting the possibility that at least part of the M33-related history is encoded in satellite exchange or group-accretion pathways.
In our SFH, these timescales align best with the $\sim$2--3 Gyr onset and the $\sim$1 Gyr peak.

As an additional channel, the accretion of a relatively massive, gas-rich dwarf galaxy remains a plausible interpretation.
Such an event can supply fresh fuel and perturb the disk, leading to a temporary rise in star formation followed by a decline once the available gas is consumed or stabilized.
This interpretation is consistent with the evidence reported by \citet{2025MNRAS.543....1A}, who identify a group of clusters on retrograde orbits around M33 that are likely the product of merger activity and note that such an event may also explain the gaseous and stellar warps of the disk.

\subsection{Impact of Extinction Treatment on the Derived SFH}

Different extinction treatments can introduce systematic differences in the recovered SFH.
In addition to adopting the extinction map constructed by \citet{universe12110316} as described in Section \ref{sec:extinction correction}, we repeat the SFH analysis with two alternatives: (i) the same map but with the internal-extinction values reduced by a factor of two (the full foreground component retained), and (ii) the map of \citet[hereafter SFD98]{1998ApJ...500..525S}. 
We then compare the resulting radial SFHs to assess how sensitive the inferred amplitudes and temporal features are to the adopted extinction correction.

\begin{figure*}
	\centering
	\includegraphics[width=0.75\columnwidth]{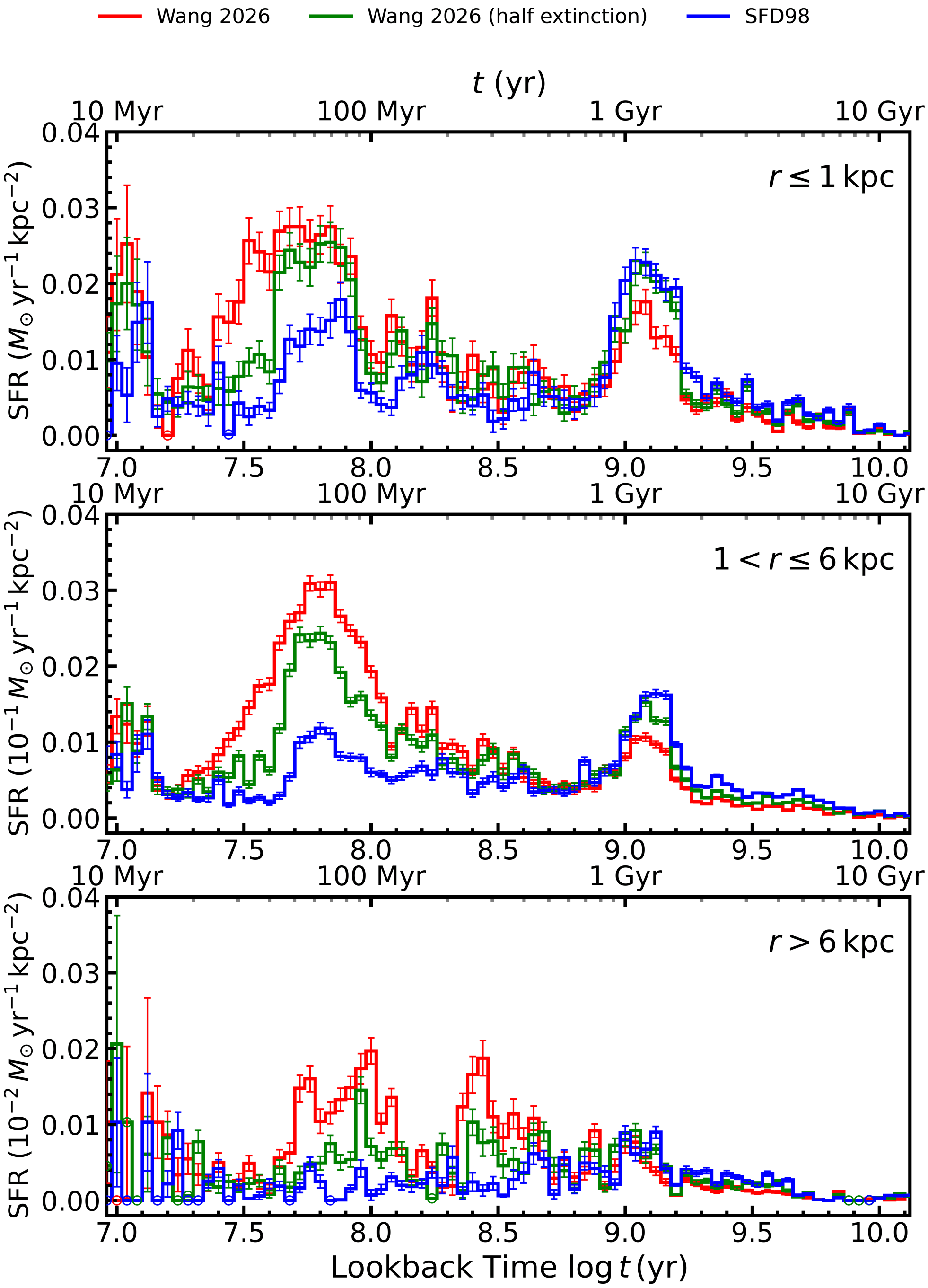}
    \caption{Radially resolved SFHs of M33 derived with three extinction prescriptions.
	From top to bottom, the panels show $r\leq1$ kpc, $1<r\leq6$ kpc, and $r>6$ kpc, respectively, using the same deprojected geometry and region selections as in the main analysis.
	The three curves in each panel correspond to \citet{universe12110316} (full; red), \citet{universe12110316} (half; green), and SFD98 (blue), all plotted as solid lines.
	Error bars for this work follow the same convention as Figure~\ref{fig:method}.
	For visual clarity, the middle and bottom panels are shown in rescaled units of $10^{-1}$ and $10^{-2}\,M_{\odot}\,\mathrm{yr}^{-1}\,\mathrm{kpc}^{-2}$, respectively, while the x-axis is lookback time in $\log t$ ($\mathrm{yr}$) with the equivalent linear-time scale indicated on the top axes.}
    \label{fig:extinction_compare}
\end{figure*}

The corresponding mean extinctions provide a direct scale for this comparison, 
$\langle A_V\rangle_{\rm Wang,full}=1.19$,
$\langle A_V\rangle_{\rm Wang,half}=0.69$,
and $\langle A_V\rangle_{\rm SFD98}=0.14$ mag.
Figure~\ref{fig:extinction_compare} shows the radial SFHs obtained under these three maps.
Except for the SFD98 case, where the $\sim70$ Myr peak is nearly suppressed in the $r>6$ kpc bin (consistent with an underestimated extinction level for M33), the main SFH conclusions remain unchanged: the three previously identified peaks are still evident, and different radial bins continue to vary in a broadly synchronized way despite amplitude differences.
At the same time, extinction choice does modulate the relative peak strengths: lower-mean-$A_V$ extinction maps tend to produce a slightly stronger $\sim1$ Gyr peak and a slightly weaker $\sim70$ Myr peak.

For comparison, \citet{2022ApJ...934...76L} constrain extinction directly in their CMD fitting on a region-by-region basis, parameterized by an $A_V$ interval from $A_V$ to $A_V+dA_V$.
Using the same convention (uniform distribution within each interval, with mean $A_V+0.5\,dA_V$), we obtain $\langle A_V\rangle_{\rm Lazzarini}=0.54$ mag.
This value is slightly lower than the Wang-half case, suggesting that extinction-systematics can account for part of the differences in SFH peak amplitudes.


\section{Conclusion} \label{sec:conclusion}

Based on a sample of M33 member stars identified from UKIRT/WFCAM photometry, we calculate SFHs in distinct regions and time intervals by fitting observed CMDs constructed from UKIRT/WFCAM NIR photometry and mock CMDs generated from stellar evolutionary tracks and star-field simulations, thereby mapping the spatially resolved SFH of M33. 

The maps cover about 1~deg$^2$ ($\sim257~\mathrm{kpc}^{2}$, deprojected) with a spatial resolution of $2-6^{\prime}$, depending on the stellar density in each region. 
The main findings are summarized below.

1. The global and radial SFHs recover three prominent features at specific lookback times, a rise beginning at $t_{\rm lookback}\sim2$--$3$~Gyr with a peak near $\sim1$~Gyr, a second rise beginning at $\sim500$--$600$~Myr with a peak near $\sim60$--$70$~Myr, and a younger peak around $\sim10$~Myr. These timescales are broadly consistent with previous constraints, including M31-M33 interaction and gas-transfer models that generate activity on $\sim1$--$3$~Gyr timescales \citep{2009Natur.461...66M,2018ApJ...864...34S}, updated orbital reconstructions of the M31-M33 system that favor first infall in most solutions but still allow earlier, more distant passages on multi-Gyr lookback timescales \citep{2025ApJ...985..121P}, and satellite-dynamics analyses suggesting that M33-related encounter/group-infall channels (e.g., satellite exchange or group accretion in the M31 environment) can operate on $\sim1$--$2$~Gyr timescales \citep{2026ApJ...999..174P}. 
Additional perturbations from other companions or accreted systems associated with M33 may also contribute, as suggested by evidence for merger-linked cluster populations and disk disturbance signatures \citep{2025MNRAS.543....1A}.

2. Although amplitudes differ with radius, the temporal variations remain broadly synchronized across radial bins, indicating a disk-wide response rather than a purely nuclear event. 
This coordinated behavior is also supported by the spatially resolved birthrate maps.
A plausible interpretation is a multi-scale mechanism in which large-scale gas supply and redistribution (e.g., interaction- or infall-related modulation) sets the background evolution, while local cloud evolution and feedback cycling regulate the short-timescale response \citep{2014MNRAS.439.3239K,2018MNRAS.479.1866K,2018ApJ...861....4S,2020MNRAS.493.2872C}.

3. Quantitatively, over the past 100~Myr, the mean SFRs in this work are $0.090\pm0.009$~$M_{\odot}\,{\rm yr}^{-1}$ ($r\leq1$~kpc), $0.802\pm0.018$~$M_{\odot}\,{\rm yr}^{-1}$ ($r>1$~kpc in PHATTER), and $1.503\pm0.026$~$M_{\odot}\,{\rm yr}^{-1}$ (all regions). Compared with \citet{2022ApJ...934...76L}, the central recent bin is broadly consistent within uncertainties, while the non-central components are significantly higher in this work. For 100~Myr to 13.2~Gyr, we obtain $0.010\pm0.001$, $0.101\pm0.002$, and $0.019\pm0.001$~$M_{\odot}\,{\rm yr}^{-1}$ for $r\leq1$~kpc, $1<r\leq6$~kpc, and $r>6$~kpc, respectively, relative to \citet{2017MNRAS.464.2103J}, the central value is lower while the outer bins are higher. These offsets are plausibly related to differences in spatial resolution, tracer selection and model sensitivity, extinction treatment, and, for LPV-based comparisons, time-binning and lifetime corrections.

4. The primary effect of extinction correction is to modulate amplitudes rather than reshape the temporal structure of the M33 SFH: lower mean $\langle A_V\rangle$ modestly enhances the $\sim$ 1 Gyr peak and diminishes the $\sim$ 70 Myr peak. 
Adopting the SFD98 extinction correction (with markedly lower $\langle A_V\rangle$) nearly suppresses the $\sim$ 70 Myr peak at $r>6$~kpc, consistent with an underestimation of extinction in M33's outer disk.


\acknowledgments 
We are very grateful to the anonymous reviewer for the constructive comments and suggestions, which have significantly improved this work.
It is a pleasure to thank Prof. Jian Gao for the invaluable discussions and insights. 
This work is supported by the National Natural Science Foundation of China (12133002, 12303030, 12373048), the National Key R\&D Program of China No. 2025YFF0511004, the Shandong Provincial Natural Science Foundation (ZR2024QA236), the CSST Project (CMS-CSST-2025-A11, CMS-CSST-2025-A14), and the Collaborative Innovation Team of Shandong Key Laboratory of Space Environment and Exploration Technology.
The numerical computations were conducted on the Qilu Normal University High Performance Computing, Jinan Key Laboratory of Astronomical Data.

%





\bibliography{paper}{}
\bibliographystyle{aasjournal}



\end{CJK*}
\end{document}